\documentclass{webofc}

\usepackage{comment}
\usepackage[varg]{txfonts}   
\usepackage{array}
\newcolumntype{R}{>{\raggedright\arraybackslash}p{0.325\linewidth}}
\usepackage{hyperref}
\usepackage{url}
\usepackage[normalem]{ulem}

\newcommand{\nyuad}{New York University Abu Dhabi, PO Box 129188 Saadiyat Island, Abu Dhabi, United Arab Emirates}
\newcommand{\nyuadcass}{Center for Astrophysics and Space Science (CASS), New York University Abu Dhabi, PO Box 129188 Abu Dhabi, United Arab Emirates}
\newcommand{\unipd}{Dipartimento di Fisica, Universitá degli Studi di Padova, Italy}
\newcommand{\infnpd}{Istituto Nazionale Fisica Nucleare (INFN), Sezione di Padova, via Marzolo 8, I-35131 Padova, Italy}
\newcommand{\brera}{INAF, Brera Astronomical 
Observatory, via Brera, 28, I-20121 Milano, Italy}
\newcommand{\unive}{Department of Environmental Sciences, Statistics and Computer Science, Ca’ Foscari University of Venice, via Torino 155, I-30170 Venezia, Italy}
\newcommand{\unipi}{Department of Physics, University of Pisa, via Buonarroti 3, I-56127 Pisa, Italy}
\newcommand{\unibo}{Dipartimento di Fisica e Astronomia, Università di Bologna, Via Gobetti 93/2, I-40129 Bologna, Italy}

\hypersetup{colorlinks=true,citecolor=blue,urlcolor=blue,linkcolor=blue}
\makeatletter
\renewcommand\@InstituteFont{\normalfont\footnotesize}
\def\@parseinstitute{\par%
  \count@ \z@
  \expandafter\@countand\@institute\and\@nil\and
  \setcounter{@institutecpt}{0}%
  \@InstituteFont
  \global\woc@nbinstitutes \z@
  \expandafter\@typesetinstitute\@institute\and\@nil\and
  \par
}
\def\@typesetinstitute#1\and{%
  \advance\count@ \m@ne
  \global\advance\woc@nbinstitutes \@ne
  \refstepcounter{@institutecpt}%
  \ifnum\count@>-1\relax
    \@textsuperscript{\normalfont\the@institutecpt}\,\ignorespaces#1\unskip
    \ifnum\count@>0\relax;\ \fi
    \expandafter\@typesetinstitute
  \fi
}
\let\woc@origbibliography\thebibliography
\renewcommand\thebibliography[1]{\woc@origbibliography{#1}\small}
\makeatother
\begin{document}
\title{The redshift distribution and CTAO detectability of 421 new blazars of the 1FLAT catalog}
%
%

\author{
        \firstname{Leandro} \lastname{Silveri}\inst{1,2}\fnsep 
            \thanks{\email{leandro.silveri@nyu.edu}} 
            \and
            \firstname{Michele} \lastname{Doro}\inst{3,4}\fnsep
            \and 
        \firstname{Laura} \lastname{Fronte}\inst{5}\fnsep
            \and
        \firstname{Paolo} \lastname{Giommi}\inst{2,6}\fnsep 
            \and
        \firstname{Sara} \lastname{Leardini}\inst{1,2}\fnsep 
            \and
        \firstname{Stefano} \lastname{Marchesi}\inst{7}\fnsep 
            \and
        \firstname{Brando} \lastname{Mazzon}\inst{8}\fnsep 
            \and
        \firstname{Francesco} \lastname{Metruccio}\inst{3}\fnsep 
            \and
        \firstname{Ruihao} \lastname{Pan}\inst{7}\fnsep 
            \and
        \firstname{Federica} \lastname{Sibani}\inst{7}\fnsep 
            \and
        \firstname{Petra} \lastname{Terrosu}\inst{7}\fnsep
            \and
        \firstname{Francesco} \lastname{Arneodo}\inst{1,2}\fnsep
        \and
        \firstname{Francesca} \lastname{Bovolon}\inst{3}
}

\institute{
    \nyuad \and \nyuadcass 
\and
    \unipd \and \infnpd
\and
    \unipi
\and
    \brera
\and 
    \unibo 
\and
    \unive
}

\abstract{We present a study of the redshift distribution of 421  blazars from the 1FLAT catalog that are counterparts of previously unassociated 
Fermi-LAT 4FGL-DR4 
$\gamma$-ray sources. 
The redshift analysis was performed using Firmamento, a web-based environment that provides public access to astronomical data from multiple telescopes, enabling participation in astrophysics research by professional physicists, undergraduate researchers and citizen scientists.
We obtained the redshift by retrieving data from the literature, verifying it with the corresponding optical spectrum, when available, and verifying its consistency with the Spectral Energy Distribution (SED). We used the redshift value to evaluate the detectability of each source with currently operating IACTs and with the forthcoming Cherenkov Telescope Array Observatory (CTAO).
CTAO will be an international observatory for high-energy astrophysics, with three classes of Cherenkov telescopes located in Chile and Spain.
Our preliminary results indicate that a significant fraction of these 421 new identifications have a detection probability of at least 25\% with a moderate CTAO exposure, and roughly half of them reach this probability with a deep observation.
This work represents the starting point for 2FLAT, the second version of our previous publication, based on the recently released Fermi FL16Y catalog. It highlights the scientific potential of open-data infrastructures for high-energy astrophysics and, in particular, for the characterization of blazar populations.
}
 \maketitle
\section{Introduction}
\label{intro}

Firmamento \cite{Firmamento, firmamento-web} is a web-based platform\footnote{\url{http://firmamento.space}} developed for multi-frequency and multi-messenger astronomy research. It retrieves, prepares and combines data from almost a hundred astronomical catalogs. It integrates visualization tools, spectral energy distribution analysis, and machine-learning methods to make large astronomical datasets accessible both to professional researchers and citizen scientists.  

One of its most developed application is to identify and study high-energy cosmic sources such as blazars. Starting from FERMI-LAT \cite{FERMI-LAT} data, a group of scientists, undergraduate and high school students compared the $\gamma$-ray sources (4FGL-DR4 \cite{4FGL-DR4}) and the active galactic nuclei (4LAC-DR4 \cite{4lac}) catalogs, systematically testing their associations, with a special focus on the 1336 still unassociated on the former. This effort resulted in the 1FLAT catalog of blazars \cite{1FLAT}: in 421 cases out of the 1336 unassociated sources of 4FGL-DR4, it has been possible to identify a solid blazar counterpart to the Fermi-LAT sources, reducing the fraction of unassociated sources in the sky from 25\% to 17\%. These 421 targets match the population statistics of the larger sample of $\sim$3300 blazars previously found in the 4FGL-DR3, except for having lower $\gamma$-rays energy flux \cite{1FLAT}.

Another tool developed during the 1FLAT project is an algorithm for the automatic retrieval of redshifts from the literature. The distance of a blazar is an extremely relevant parameter for the modeling of its physical properties and for its observability at all wavelengths, and gamma rays in particular trace very efficiently the particle acceleration in the ultrarelativistic jet. Upcoming very-high-energy (VHE) observatories such as the Cherenkov Telescope Array Observatory (CTAO) \cite{CTAO}, under construction at the Roque de Los Muchachos Observatory (Spain) for its northern array and close to the ESO Cerro Paranal site in Chile for the southern one, could shed light on these sources; given the limited observation time available, it is crucial to understand which of them can be detected, and to distinguish the cases where a simple scan of the field of view is sufficient from those requiring dedicated time.

The goal of this work is therefore to provide the redshift of the 421 new blazars discovered in the 1FLAT catalog and to assess their CTAO observability. The activity started with the MasterClass ``Firmamento4CTAO'', a pilot citizen-science and high-energy astrophysics project organized by CTAO in June 2025 at the CTAO Central Organisation Headquarters (Bologna), as the final work of the Master in Science Communication of the University of Padova\footnote{\url{https://uel.unipd.it/en/masters/mcs-science-communication/}}. Bachelor students from the University of Bologna developed the search, tutored by scientists, and are included as co-authors of this work. Sec.~\ref{sec-redshift} discusses the method of redshift determination and the resulting distribution, Sec.~\ref{sec-ctao-det} the definition of CTAO detectability; we conclude in Sec.~\ref{conclusions}.

\section{Redshift estimation}
\label{sec-redshift}

\subsection{Description of the methods}
\label{2.1}
Firmamento can support the retrieval of a previously measured redshift value from astronomical catalogs or the estimation of the redshift of extragalactic sources using several complementary methods. First, it performs direct queries to 18 astronomical catalogs providing spectroscopic and photometric redshift compilations, listed together with their corresponding references in Table~\ref{tab:Z_cats}. Second, it issues transparent queries to the NED and SIMBAD online services, enabling the retrieval of redshift measurements and related information from these widely used astronomical databases. Third, it allows the user to overlay and interactively adjust a template spectrum of a standard giant elliptical galaxy, representative of the typical host galaxy of blazars, to assist in the estimation of the source redshift. Finally, it can overlay a quasar (QSO) emission template, including the contributions from the infrared torus, the accretion disk emission (the ``blue bump'') and the coronal X-ray component, to support the characterization of the source spectral energy distribution and its redshift. By combining one or more of these approaches, it is possible either to retrieve a robust redshift measurement or to derive a reliable redshift estimate for many of the sources in the 1FLAT catalog.

\begin{table}[h]
\centering
\footnotesize
\caption{List of the catalogs queried by the ``Get Redshift'' button in Firmamento}
\begin{tabular}{@{}l@{\hspace{0.7em}}R@{\hspace{1.2em}}l@{\hspace{0.7em}}R@{}}
\hline
Catalog & Reference & Catalog & Reference \\
\hline
1CGH      & Arsioli et al. 2025, MNRAS, 539, 1458   & DESI-DR1   & Abdul-Karim et al. 2025, arXiv:2503.14745\\
3HSP      & Chang et al. 2019, A\&A, 632, A77       & ERASS-LS10 & Salvato et al. A\&A, 704, A344\\
4LAC-DR3  & Ajello et al. 2022, ApJS, 263, 24       & EUCL-Gal   & Euclid Collaboration\\
5BZCAT    & Massaro et al. 2015, Ap\&SS, 357, 75    & LAMOST-DR9 & Lyu, Wu et al., ApJS in press\\
6DF       & Jones D.~H. et al. 2009, MNRAS, 399, 683 & MILLIQUAS & Flesch et al. 2015, PASA, 32, e010\\
BL-SHAW   & Shaw M.~S. et al. 2013, ApJ, 764, 135   & PHOT-Z     & Brescia M. et al. 2019, MNRAS, 489, 663\\
C3R2-DR3  & Stanford S.~A. et al. 2021, ApJS, 256, 9 & SDSS      & Abolfathi et al. 2018, ApJS, 235, 42\\
C3R2-KMOS & Euclid Collaboration 2020, A\&A, 642, A192 & ZCAT    & Huchra et al. 1992, Bull. Inf. C.D.S. 41, 31\\
DESI-N+S  & Duncan 2022, MNRAS, 512, 3662           & ZBLLAC     & Landoni et al. 2020, ApJS, 250, 3\\
\hline
\end{tabular}
\label{tab:Z_cats}
\end{table}

\subsection{Redshift distribution by redshift estimator}
\label{2.2}
Among the 421 blazars in the 1FLAT catalog, a confident redshift value, either measured or firmly estimated, could be secured for 233 sources ($\sim$55\%) through the methods available in Firmamento described above. For the rest of the sources only lower limits could be established, so these are not included in the distributions discussed below. The left panel of Fig.~\ref{fig:distributions} shows the redshift distribution of these 233 sources by redshift estimator used. The largest fraction, 141 sources ($\sim$60\%), was obtained through a fit with a giant elliptical galaxy template (FIT), representative of the blazar host. This exploits the fact that at relatively low redshift, below 0.7, the host galaxy’s emission is visible in the infrared-optical part of the SED. A second group of 79 sources ($\sim$34\%) had a spectroscopic redshift, obtained from optical surveys (Spectral). In particular, 34 redshifts ($\sim$43\%) come from DESI-DR1, 33 ($\sim$42\%) from SDSS-DR19, and 12 ($\sim$15\%) from eRASS. The remaining 13 sources ($\sim$6\%) were estimated by fitting a QSO emission template (BLUE BUMP). In this case the blue bump coming from the accretion disk dominates over the host galaxy contribution, which is typical of distant sources. The overall distribution has a clear peak between $z \sim 0.2$ and $z \sim 0.5$, with a median redshift $z_\mathrm{median} = 0.40$. A long tail extends to $z \sim 2.7$, populated by a few sources for which only the FIT or BLUE BUMP methods were used. 

\subsection{Redshift distribution by synchtoron peak}
\label{2.3}
\begin{figure}[h!t]
    \centering
    \includegraphics[width=0.49\linewidth]{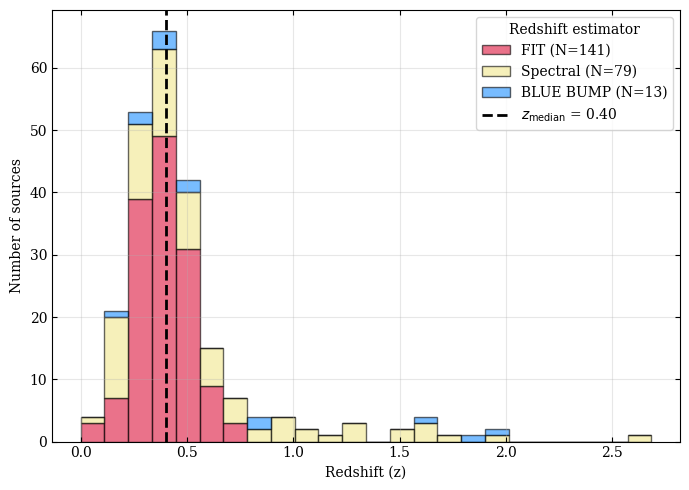}\hfill
    \includegraphics[width=0.49\linewidth]{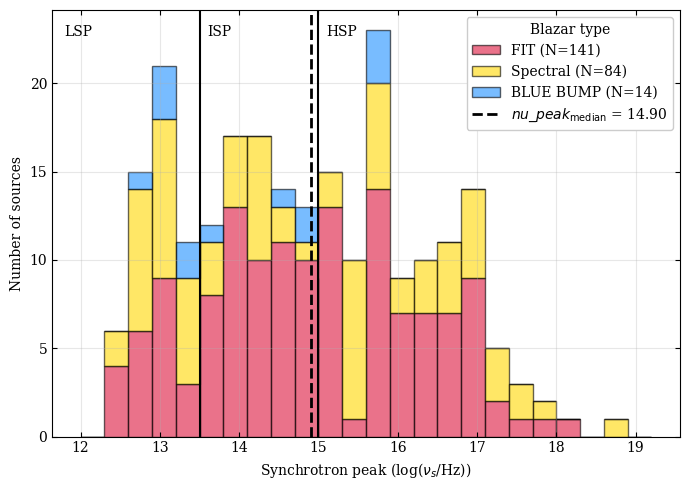}
    \caption{\textit{Left:} redshift distribution of the 1FLAT blazars by redshift estimator (measured values only, lower limits excluded); see Sec.~\ref{2.2}. \textit{Right:} synchrotron peak distribution for the same sample; see Sec.~\ref{2.3}. In both panels the dashed black line marks the median and the colors indicate the method used for the redshift estimation (FIT in red, Spectral in yellow, BLUE BUMP in blue).}
    \label{fig:distributions}
\end{figure}

The right panel of Fig.~\ref{fig:distributions} illustrates the distribution of the synchrotron peak, $\log(\nu_s/\text{Hz})$, for 239 blazars from the 1FLAT catalog, specifically excluding lower-limit measurements (LL). The histogram further breaks down this distribution based on the redshift estimation method utilized (detailed in Sections \ref{2.1} and \ref{2.2}): FIT, Spectral, or Blue Bump. Examining the three subclasses individually, for the 56 LSP sources the redshift was estimated via FIT in 42.9\% of the cases (24), via Spectral in 46.4\% (26) and via Blue Bump in 10.7\% (6); for the 70 ISP sources the corresponding fractions are 71.4\% (50), 22.9\% (16) and 5.7\% (4); and for the 113 HSP sources they are 59.3\% (67), 37.2\% (42) and 3.5\% (4). A key finding derived from this analysis is that our redshift determination methodology does not exhibit a clear dependency on the $\nu_{\text{peak}}$ value: the relative proportions of the applied estimation methods remain consistent across the entire $\nu_{\text{peak}}$ parameter space.

\section{CTAO detectability estimation}
\label{sec-ctao-det}
The CTAO is the next-generation ground-based observatory for VHE gamma-ray
astronomy, covering $\sim$20\,GeV to 300\,TeV via the imaging atmospheric
Cherenkov technique \citep{ctaoConcept2019}. Building on H.E.S.S., MAGIC and
VERITAS, it will deliver up to an order-of-magnitude better sensitivity,
improved angular and energy resolution and an unprecedented temporal
response, operating as the first open gamma-ray observatory
\citep{ctaoScience2019}. Its approved Alpha Configuration comprises 64
telescopes of three sizes across two sites: CTAO-North (La Palma, Spain),
optimised for low energies and extragalactic science, and CTAO-South
(Paranal, Chile), covering the full energy range with a Galactic focus.
Established as an ERIC in January 2025, the observatory is now under
construction, with intermediate arrays expected to enable early science from
2026 \citep{ctaoEric2025}. Among its extragalactic targets, blazars dominate
the VHE sky and their rapid variability probes particle acceleration in the
innermost jet, while constraining the extragalactic background light, the
intergalactic magnetic field and Lorentz-invariance violation
\citep{ctaoScience2019}.

Beyond dedicated pointings, the cumulative sky coverage achieved over the
observatory lifetime can be exploited. We consider here the two
complementary strategies DEEP and EXPO~\cite{CoronadoBlazquez2021}. In the
DEEP strategy, a single extended region is observed with the full array,
guaranteeing maximal sensitivity, computed at 3~mCrab\footnote{The milli-Crab
(mCrab) is a flux unit defined as one thousandth of the gamma-ray flux of the
Crab Nebula, the standard candle of VHE gamma-ray astronomy, integrated above
a given energy threshold. Roughly, $1$\,mCrab corresponds to an integral flux
of $\sim5\times10^{-14}$\,ph\,cm$^{-2}$\,s$^{-1}$ above $\sim100$\,GeV}; its
main limitation is the small surveyed area and the background systematics of
long, uninterrupted exposures. In the EXPO strategy, no dedicated observation
is required: the envelope of all individual pointings accumulated over the
lifetime defines a large effective footprint. Extrapolating from $6.5$\,yr of
MAGIC stereoscopic data over $10$\,yr of two-array operation, the CTAO is
expected to cover on average $\sim44\%$ of the sky for a mean of $\sim40$\,h
per pointing ($\sim3\times10^{4}$\,h total), providing the widest sky coverage
of any CTAO observing mode at the cost of a non-uniform, hard-to-predict
exposure map, with a sensitivity roughly half that of the DEEP exposure, at
6~mCrab \citep{CoronadoBlazquez2021}.

The probability of detection has been computed as described in \cite{TEV_Detectability}, starting from the radiation energy flux $\nu F(\nu)$ measured at the synchrotron peak $\nu_{p}$. The values of $\nu_p F(\nu_p)$ are divided into 6 bins, and each bin is assigned a detection probability with current IACTs using a frequentist definition, i.e. the fraction of identified blazars in that bin that are also present in TeVCat \cite{tevcat}. The probability for the CTAO extragalactic surveys is then estimated assuming that they extend the reach to sources about 3 times fainter, i.e. computing the probability with a current IACT as if the source were 3 times brighter (0.5 dex higher in log scale). A third level is obtained in the same fashion, assuming a deep survey with a further factor 3 in sensitivity.

\begin{figure}[h!t]
    \centering
    \includegraphics[width=0.8\linewidth]{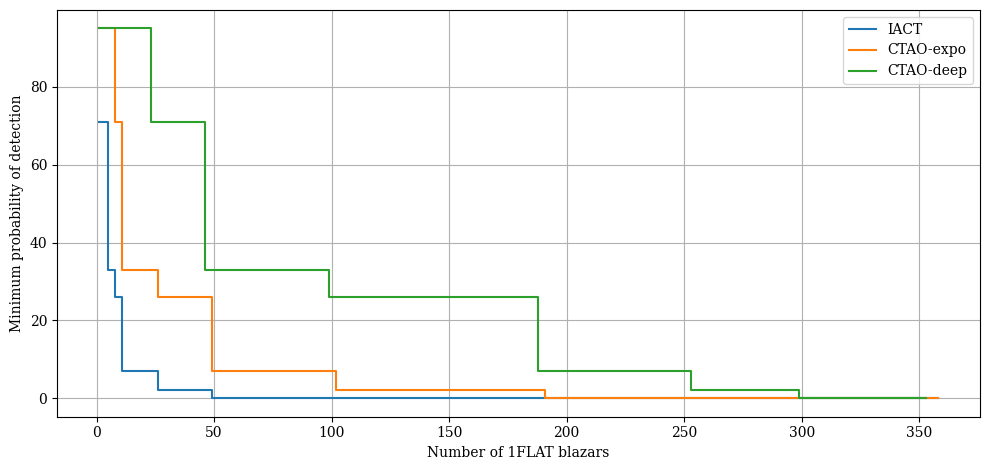}
    \caption{
    Distributions of the number of 1FLAT blazars having an estimated detection probability above the thresholds of 2\%, 7\%, 26\%, 33\%, 71\%, and 95\%. Computed for current IACTs (blue), the CTAO EXPO strategy (orange) and the CTAO DEEP strategy (green). Lower limits are excluded.
    }
    \label{fig:CTAO_det_prob}
\end{figure}

As shown in Figure~\ref{fig:CTAO_det_prob}, even the EXPO strategy alone significantly increases the number of blazars that can be reached: the number of sources with a detection probability of at least 25\% grows from a handful with current IACTs to about 50 in the EXPO case, and to roughly 100 -- close to half of the sample with a measured redshift -- in the DEEP case. This is a direct consequence of the improved sensitivity, which shifts a large fraction of the population across the detectability threshold without requiring any dedicated pointing in the EXPO case.

\section{Conclusions}
\label{conclusions}

Using the Firmamento open-data environment, we secured a confident redshift for 233 ($\sim$55\%) of the 421 blazars that 1FLAT associates with previously unassociated 4FGL-DR4 $\gamma$-ray sources. The distribution peaks between $z\sim0.2$ and $z\sim0.5$, with $z_\mathrm{median}=0.40$ and a sparse tail up to $z\sim2.7$. Host-galaxy template fits dominate ($\sim$60\%), followed by optical spectroscopy ($\sim$34\%) and blue-bump fits ($\sim$6\%); their relative weight is stable across the synchrotron peak range, so the method introduces no obvious bias against any blazar subclass.

Folding these redshifts into the detectability estimator of \cite{TEV_Detectability}, we find that even the EXPO strategy, which requires no dedicated observing time, raises the number of sources with a detection probability above 25\% by roughly an order of magnitude with respect to current IACTs, while a DEEP exposure brings about half of them into that regime. A large fraction of the 1FLAT sample is therefore a natural, low-cost target list for the early CTAO extragalactic programme, and a prerequisite for population-level studies. These preliminary results will be consolidated in 2FLAT, based on the recent Fermi FL16Y compilation. Finally, this work illustrates how an open-data platform lets professional researchers and students contribute jointly to a research-grade analysis: it originated from the ``Firmamento4CTAO'' MasterClass, and students are co-authors of this contribution.

%

\bibliography{proceeding} 

\end{document}